\documentclass[
 aip,
 amsmath,amssymb,
 reprint,%
]{revtex4-1}

\usepackage{graphicx}
\usepackage{capt-of} 
\usepackage{dcolumn}
\usepackage{bm}

\usepackage[utf8]{inputenc}
\usepackage[T1]{fontenc}
\usepackage{mathptmx}
\usepackage{etoolbox}
\usepackage{siunitx}

\usepackage[hidelinks]{hyperref}

\makeatletter
\def\@email#1#2{%
 \endgroup
 \patchcmd{\titleblock@produce}
  {\frontmatter@RRAPformat}
  {\frontmatter@RRAPformat{\produce@RRAP{*#1\href{mailto:#2}{#2}}}\frontmatter@RRAPformat}
  {}{}
}%
\makeatother
\begin{document}

\preprint{AIP/123-QED}

\title[MEOWs]{Modified-Exponential ``Optimal Waveforms'' (MEOWs):\texorpdfstring{\\}{ }Mimicking true steady planar extensional flows in shear across materials by solving the inverse problem}
\author{Zhaofeng Peng}
 \altaffiliation{Z.P. and C.M. contributed equally to this work.}
\author{Clara Middleton}%
 \altaffiliation{Z.P. and C.M. contributed equally to this work.}

\author{Sai Srivatsa Kumar Ganugapati}

\author{Sara Watson}

\author{Todd Emrick}

\author{Laurel Kroo}
 \email{lkroo@umass.edu.}
\affiliation{%
Department of Polymer Science and Engineering, University of Massachusetts Amherst, Amherst, MA 01003, USA
}%

\date{\today}

\begin{abstract}
We introduce a new large-amplitude shear rheometry technique to mimic a true steady planar extensional flow in time by modifying the waveform known as Exponential Shear (originally posed by Doshi and Dealy in 1987 \cite{doshi1987exponential}). This new class of strain history (Eq. \eqref{MEOWs:1}), termed Modified-Exponential ``Optimal Waveforms'' (MEOWs), is designed to match the stress evolution of viscoelastic materials in time to steady planar extension, eliminating the need for ``effective rates'' of the material response as posed recently as corrections to project the transient \cite{kroo2025unifying} and steady-state responses \cite{king2026new} of exponential shear onto steady planar extension. Using our new closure approach, the transient extensional viscosity in response to this waveform collapses simply to the total principal stress divided by the (prescribed) constant Hencky strain rate for all viscoelastic materials: $\eta^+ = \Delta \sigma_p / \dot{\varepsilon}$.
While this approach of matching the principal polymer-stress difference $\left(\Delta {\sigma}_{p}\right)$ via constitutive closure to construct the waveform requires some \textit{a priori} knowledge of the material, the experimental benefit is significant: MEOWs achieve a much less aggressive waveform than exponential shear, which expands the range of accessible Hencky strain rates and amplitudes before reaching the physical limits of the rheometer (approximately $\varepsilon_f = 25$ for MEOWs at $\textrm{Wi} = 2/3$ vs. approximately $\varepsilon_f =6$ in exponential shear for $\textrm{Wi} = 2/3$ for a sample fluid with relaxation time $\tau=\qty{0.71}{s}$). This opens a dramatically larger operational space where we have the capability to more precisely control coil-stretch dynamics in time, achieve finite extensibility, and hold polymer chains open for longer durations than in exponential shear across a range of extensional rates and materials. In this study, we demonstrate the construction of MEOWs with an example constitutive model (upper-convected Maxwell) for a polyisobutylene (PIB) Boger fluid. This waveform is then used to study both the transient (uncoiling dynamics) and steady state (i.e., either a response proportional to polymeric contribution to the zero shear viscosity of the fluid when $\mathrm{Wi} < 1/2$ or finite extensibility when $\mathrm{Wi} >1/2$) material responses of PIB across a wide range of Weissenberg numbers ($\mathrm{Wi} = 0.4$--5). Finally, we demonstrate how sequences of alternating characterization (chirps) and large-amplitude actuation (MEOWs) drive polymeric liquids through path-dependent microstructural states. Specifically, we show an example where chain scission dramatically reduces the relaxation time of the fluid on each MEOW. Consequently, to mimic sequences of steady planar extensions at constant Weissenberg number ($\mathrm{Wi}=1$), both the Hencky strain rate and the shape of the MEOW are updated after each small-amplitude chirp, using the updated relaxation time to inform the subsequent MEOW construction. Because these transient shear rates are extreme, we experimentally validate this approach during these chirp--MEOW sequences to ensure no unintended effects arise from instabilities or secondary flows, via direct, full-field high-speed rheo-birefringence imaging in a cone-and-plate rheometer on an ARES-G2. This method may open a new field of sophisticated, flow-directed precision assembly and chemistry using polymeric liquids in sequences of strong flows. 
\end{abstract}

\maketitle


\section{Introduction}
Rheometry (Greek translation ``flow-measurement'') has historically had a purpose: the systematic mechanical characterization of complex fluids. Characterization is typically necessary to identify low-dimensional mechanical properties (relaxation time, viscosity, etc.) that can be used to summarize the behavior of a material under diverse conditions. 

However, over the past century, some particular flow histories have been posed for the purpose of deliberately achieving a desired material response---instead of for characterization. This class of ``actuation'' flows is most common in high amplitude extensional flow types. For example, Schaefer \textit{et al.}\cite{schaefer_stretching_2021} investigated the flow-induced crystallization of \textit{Bombyx mori} silk proteins, which crystallize due to the  combination of extensional flow (orientation and alignment of proteins) coupled with intermolecularly interacting ``sticky'' patches (ionic calcium bridges). 
More subtle intermolecular dynamics were investigated by Sridhar \textit{et al.}\cite{sridhar_rheological_2007}, who explored the coil-stretch transition in a dilute polystyrene Boger fluid using a filament stretching rheometer to investigate the presence of hysteretic glassy states that depend on the input Hencky strain rate, $\dot{\varepsilon}_{\text{min}}<\dot{\varepsilon}<\dot{\varepsilon}_{\text{max}}$, such that polymer chains within this hysteresis window are kinetically frozen in a stretched-state energy minimum.

In shear flows, the community has also considered flow as an actuation/driving field for responsive materials. Wei \textit{et al.}\cite{wei_megasupramolecules_2015} synthesized megasupramolecules with telechelic functionality that exhibit pairwise assembly at rest, and elongate and dissociate in shear flow as jet fuel additives for improved mist control. Most recently, Chertok \textit{et al.}\cite{chertok_effect_2025} conducted coarse-grained molecular dynamics simulations of single-chain nanoparticles (SCNPs), where they investigated the role of shear flow applied during nanoparticle crosslinking and how the applied flow would influence morphology, finding that differences in precursor morphology dictated assembly and behavior in flow (i.e., higher ``linker'' or reactive bead fraction), and that increasing flow strength shifted SCNP distribution towards larger domain sizes. These examples of simple, chemically or sterically reconfigurable microstructures that can be directed with flow are intriguing---and they open the question of how to generalize microstructure-flow design to perform more sophisticated, flow-directed chemical processes. 

Experimentally studying microstructures in these classes of high strain-rate flows is experimentally challenging. In extensional rheometry, specialized instruments generate these strong flow conditions, but they are often costly and have limitations, arising from various effects across methods, including exponentially increasing surface effects, gravity effects/sagging, partial slip at the walls of microfluidic channels, or restrictions on the length of travel of stages. Examples of these instruments include the filament stretching rheometer (FSR)\cite{mckinley2002filament}, capillary breakup extensional rheometer (CaBER)\cite{anna2001elasto}, dripping-onto-substrate (DoS) method\cite{dinic2017pinch}, the four-roll mill, and microfluidic-based methods such as Optimized Shape Cross-slot
Extensional Rheometers (OSCER/OUBER)\cite{haward2023extensional1,haward2023extensional2}. 
Consequently, the need for transient shear protocols that can precision-recreate stretch histories in extension is evident, given that torsional rheometers are much more easily accessible than these various extensional flow-producing instruments, and can perform strain histories homogeneously throughout samples. 

This dramatic shift in paradigm from measurement of complex fluids to the intentional directed control of microstructure with flow represents a distinct pivot within the field of rheology, separate from rheometry. We refer to this concept as ``flow programming'' or \textit{rheopoiesis}---to \textit{make} with flow via the systematic design of deformation histories to prescribe a material's response, potentially enabling directed assembly of matter with the use of specific, high rate and high amplitude time-varying flows.    

In this work we revisit and adapt perhaps the most canonical ``rheopoiesis'' example: how can we systematically perform coil-stretch on polymer chains with a shear rheometer at any prescribed extensional rate to exactly mimic the time-evolving pathway of a steady planar extension?  

Here we introduce Modified-Exponential ``Optimal Waveforms'' (MEOWs) as a method to closely mimic the stress growth of steady planar extension in time, for the purpose of controlling coil-stretch evolution homogeneously on polymeric molecules in solution with a commercial torsional rheometer. Previously, Doshi and Dealy in 1987 \cite{doshi1987exponential} showed that matching the elongation ratio in shear and in planar extension results in a transient shear waveform known as ``Exponential Shear''---however, Kroo \textit{et al.} in 2025 \cite{kroo2025unifying} showed that the angles of principal material stretch ($\chi$) and principal polymer stress ($\theta$) are not collinear at moderate to low Weissenberg numbers in prototypical viscoelastic fluids. Kroo \textit{et al.} further posited a rate correction to the material function that corrected for this discrepancy in these two evolving angles (inherently Wi-dependent), to project the time-evolving material response in an exponential shear strain history onto the predicted transient response to a truly steady planar extensional strain history. \citet{king2026kinematic} in 2026 later showed that, if concerned with only the characterization of steady-state material responses, a different projected rate collapses more compactly to relate steady shear to planar extension (and is Wi-independent). They later used this more compact effective rate with exponential shear to study steady states of materials \cite{king2026new} in response to an exponential shear waveform. 

Here we show that instead of either of these post-correction/projections in the material function, we can simply solve the inverse problem and pre-correct the waveform itself to account for the non-affinity between material elements (conceptually, a form of ``slipping'' between adjacent parts of the material), and use an identical material function to planar extension (where the material response is characterized by the transient extensional viscosity, which becomes simply $\eta^+ = \Delta \sigma / \dot{\varepsilon}$; the total principal stress divided by the prescribed constant Hencky strain rate). This approach is more elegant than exponential shear because it mimics the true transient dynamics of extension more accurately in time (which can be crucial to material mutation and conformation dynamics in nonlinear regimes). This is particularly important because time-varying strain histories in complex fluids give rise to transient behaviors of microstructure that cannot always be reconstructed from steady states. Unlike previous approaches, this class of waveform does require knowledge about the material to construct the waveform itself, but does not require any of the previously posed corrections to the definition of transient extensional viscosity---as have been posited over the last 40 years to interpret/project exponential shear onto steady planar extension\cite{doshi1987exponential,kwan1999brownian,kwan2001experimental,kroo2025unifying,king2026new}. 


\begin{figure*}[ht!]
    \centering
    \includegraphics[width=\textwidth]{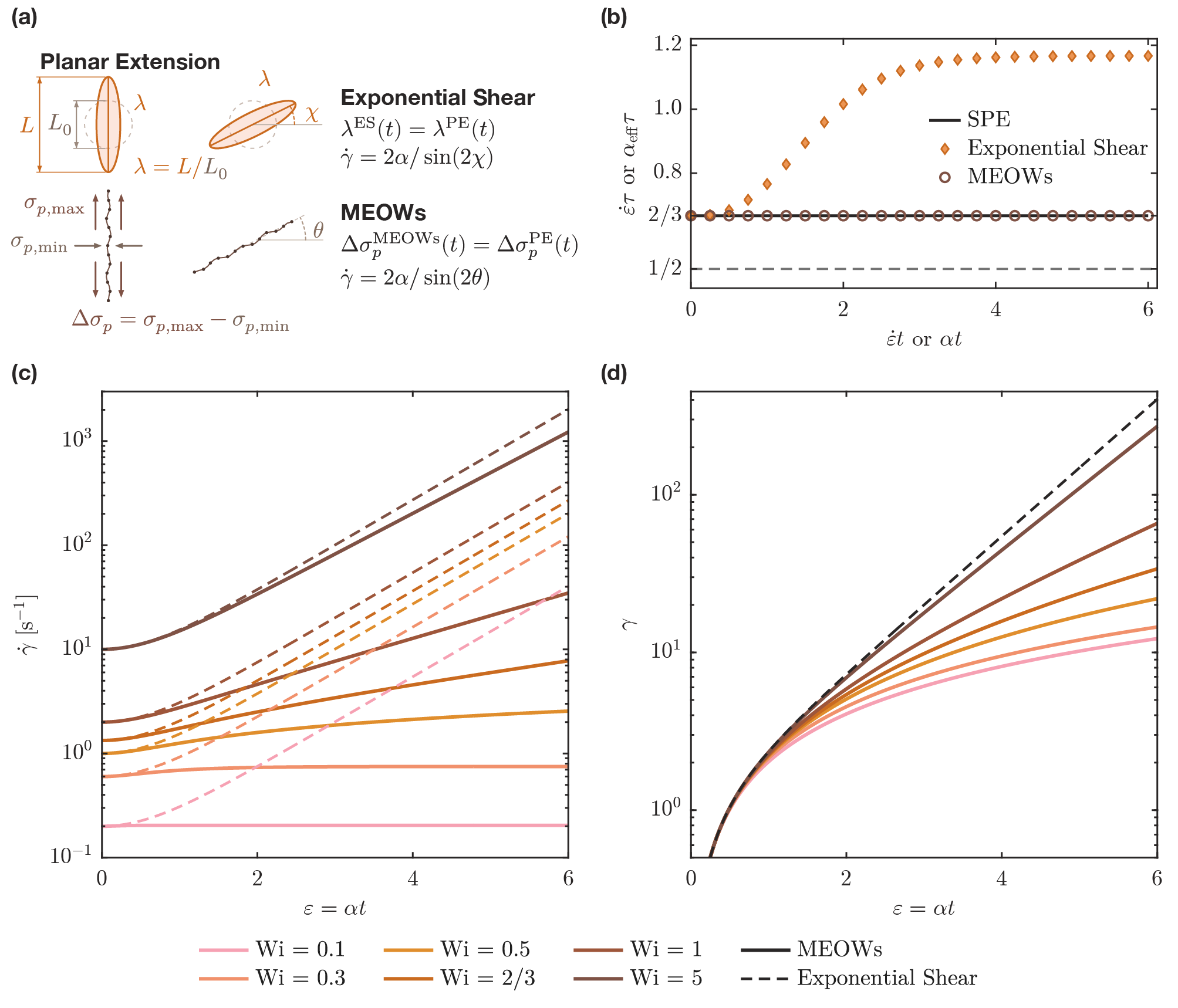}
    \caption{\textbf{Mimicking Planar Extension with Transient Shear.} (a) Exponential shear matches the principal material stretch $\lambda$ of steady planar extension, while MEOWs match its principal polymer-stress difference $\Delta\sigma_p$ (in the single-mode upper-convected Maxwell (UCM) model). Measured from the shear flow direction, $\chi$ is the angle of principal material stretch and $\theta$ is the angle of principal polymer stress. (b) Pipkin diagram and startup trajectories at $\mathrm{Wi}=2/3$. For steady planar extension (SPE), the axes show Hencky strain $\dot\varepsilon t$ and Weissenberg number $\dot\varepsilon\tau$. For both shear protocols, they show nominal strain $\alpha t$ and effective Weissenberg number $\alpha_{\mathrm{eff}}\tau$, with $\alpha=\dot\varepsilon$. The markers use transient UCM stresses to calculate the instantaneous extension rate along the principal polymer-stress direction \cite{king2026kinematic}. MEOWs follow the steady planar extension line at $2/3$. By contrast, exponential shear produces an unsteady planar extensional history. (c) Imposed shear rate (note that MEOWs are less aggressive in time) and (d) accumulated shear strain versus $\varepsilon=\alpha t$ for MEOWs (solid) and exponential shear (dashed), at $\mathrm{Wi}=0.1,\,0.3,\,0.5,\,2/3,\,1,$ and $5$. All calculations use $\tau=1\,\mathrm{s}$.}
    \label{Fig:1}
\end{figure*}

\subsection*{Modified-Exponential ``Optimal Waveforms'' (MEOWs) to mimic steady planar extension in time} 

We start by comparing the shear kinematics in both Exponential Shear (ES) and the novel Modified-Exponential ``Optimal Waveforms'' (MEOWs), as is shown in Fig. \ref{Fig:1}(a).


In the original proposal of exponential shear, Doshi and Dealy \cite{doshi1987exponential} matched the elongation ratio of a material element (i.e., ``stretch'') in both planar extension (PE) and shear, namely $\lambda_{\text{ES}}(t)=\lambda_{\text{PE}}(t)$. Here, from a material element perspective, the elongation ratio $\lambda$ is the current length of the element, $L$, divided by its original length, $L_0$, that is, $\lambda=L/L_0$. In shear, Lodge \cite{lodge1964elastic} showed that the stretch of a material element is $\lambda_{\text{shear}}=\cot\chi$, where $\chi(t)$ is the time-evolving angle between the principal axis of the Finger strain tensor corresponding to the largest eigenvalue (i.e., stretching direction of the material element) and the flow direction. \citet{lodge1964elastic} showed that for affine material deformations, $\chi(t)=\cot^{-1}\frac{\gamma+\sqrt{\gamma^2+4}}{2}$ in shear, with $\gamma(t)$ the shear strain. Matching the stretch of the material element in shear to that of the planar extension, which is $\lambda_{\text{PE}}=e^{\dot\varepsilon t}$, algebraically leads to the exponential shear waveform, given by
\begin{equation}
    \frac{\dot\gamma_{\mathrm{\ ES}}}{2\alpha} = \cosh\left(\alpha t\right) = \frac{1}{\sin2\chi}.
    \label{ES:1}
\end{equation}
Here, $\alpha$ is the prescribed constant that is intended to be the same as the target Hencky strain rate $\dot\varepsilon$ of the steady planar extension, namely $\alpha=\dot\varepsilon$. Consequently, $\varepsilon=\alpha t$ is defined as the Hencky strain in ES. Recent work by \citet{kroo2025unifying} and \citet{king2026new} elucidated, however, that the true Hencky strain rate in exponential shear varies (also originally experimentally observed by \citet{venerus2000exponential})---and does not generally produce a material response that mimics \textit{steady} planar extension for all materials: the original waveform design objective. This design objective of imposing a constant stretching rate, $\dot{\varepsilon}$, is important to precision-control micro-structural dynamical response in time. 

So rather than matching the material stretch $\lambda$, of which the characteristic angle is $\chi$, we have found that the appropriate choice to mimic steady planar extension is instead to match the time-evolving principal stress difference of the material $\Delta\sigma_p$. The extra stress tensor has a characteristic angle of $\theta$, which is the angle between the principal axis of the tensile stress $\sigma_1$ and the flow direction (Fig. \ref{Fig:1}(a)). As shown by \citet{kroo2025unifying}, $\chi$ and $\theta$ are not necessarily collinear.  
By using the angle associated with the principal stress rather than the elongation ratio, we obtain the following modified waveform, by analogy:
\begin{equation}
    \frac{\dot\gamma_{\mathrm{\ MEOWs}}}{2\alpha} = \frac{1}{\sin2\theta}.
    \label{MEOWs:1}
\end{equation}

However, this time-evolving strain rate poses a complication in that, unlike $\chi(t)$, $\theta(t)$ is a material-dependent property, where (based on the eigenvector of the stress tensor),
\begin{equation}
    \theta \equiv \frac{1}{2} \cot^{-1}\left(\frac{N_1}{2 \sigma_{yx}}\right),
\end{equation}
where $\sigma_{yx}$ is the shear stress and $N_1$ is the first normal stress difference. These stresses are \textit{responses} of a material under a prescribed strain rate waveform. Thus, to construct the waveform itself in Eq. \eqref{MEOWs:1}, it is necessary to have an \textit{a priori} prediction of the time-evolving angle of the maximum tensile stress relative to the flow direction. We explore the approach of using constitutive closure to construct these modified exponential ``optimal waveforms'' by posing an appropriate constitutive relationship between the stress tensor ($\boldsymbol{\sigma}$) and the rate of strain tensor ($\boldsymbol{\dot{\gamma}}$) to solve the following inverse problem (Eq. \eqref{MEOWs:1}): what waveform will control the material response in transient shear to identically match the material response of \textit{steady} planar extension in time? 

\subsection*{An Example Closure with the Upper-Convected Maxwell Model and Comparison to Exponential Shear}

Based on Eq. \eqref{MEOWs:1}, assuming a zero $yy$ component of the polymer shear stress tensor, namely $\sigma_{yy}=0$ (but without assuming any specific constitutive model), we can further obtain
\begin{equation}
    \dot{\gamma}_{\mathrm{\ MEOWs}} = 2\alpha\,\cosh\left[\frac{1}{2}\ln\left(-\frac{\sigma_1}{\sigma_2}\right)\right].
    \label{MEOWs}
\end{equation}
Here, $\sigma_1>0$ is the principal tensile stress, while $\sigma_2<0$ is the principal compressive stress. Conceptually, $\sigma_1$ corresponds to the maximum stress ($\sigma_{p,\,\text{max}}$) in both the shear and planar extension stress states, while $\sigma_2$ corresponds to the algebraically minimum stress ($\sigma_{p,\,\text{min}}$) in the same respective stress states, as is shown in Fig. \ref{Fig:1}(a). These two stresses can only be calculated \textit{a priori} through a specified constitutive closure. To examine the prototypical viscoelastic material response to a MEOW, we select to use the upper-convected Maxwell (UCM) model, as a convenient (and frame-invariant) baseline approach for polymeric liquids, for the waveform design, Eq. \eqref{MEOWs}.
The UCM model\cite{bird1977dynamics} is written as
\begin{equation}
    \bm{\sigma}+\tau\overset{\triangledown}{\bm{\sigma}}=\eta_p\bm{\dot{\gamma}},
\end{equation}
which describes the relationship between the polymer stress tensor $\bm{\sigma}$ and the rate-of-strain tensor $\bm{\dot{\gamma}}$. Here, $\tau$ is the relaxation time of the sample, and $\overset{\triangledown}{\bm{\sigma}}=\frac{D\bm{\sigma}}{Dt}-\left[(\nabla\bm{v})^\mathrm{T}\cdot\bm{\sigma}+\bm{\sigma}\cdot(\nabla\bm{v})\right]$ denotes the upper-convected time derivative, and $\eta_p$ is the contribution of polymer to the zero-shear viscosity.

Based on UCM (which is in the family of viscoelastic constitutive models that yields a zero $\sigma_{yy}$), the stress ratio $-\sigma_1/\sigma_2$ can be written as
\begin{equation}
    -\frac{\sigma_1}{\sigma_2}(\mathrm{Wi},\,\varepsilon)=\frac{\left(1+2\mathrm{Wi}\right)\left[1-\exp\left(-\frac{1-2\mathrm{Wi}}{\mathrm{Wi}}\varepsilon\right)\right]}{\left(1-2\mathrm{Wi}\right)\left[1-\exp\left(-\frac{1+2\mathrm{Wi}}{\mathrm{Wi}}\varepsilon\right)\right]},
    \label{stressRatio}
\end{equation}
where $\mathrm{Wi}=\alpha\tau$ and $\varepsilon=\alpha t$. This example constitutive closure can be used to fully define the MEOW waveform, given in Eq. \eqref{MEOWs}. We again notice that Eq. \eqref{MEOWs} shares striking similarities with the ES waveform, $\dot\gamma_{\mathrm{\ ES}}=2\alpha\,\cosh(\alpha t)$, with the only difference in the argument of the hyperbolic cosine function. In order to illustrate this difference, we plot the startup trajectories of steady planar extension, exponential shear, and MEOWs at $\mathrm{Wi}=2/3$ for a UCM model material system on a Pipkin diagram \cite{pipkin2012lectures}, where Hencky strain amplitude is on the horizontal axis and Weissenberg number on the vertical axis, shown in Fig. \ref{Fig:1}(b). For both exponential shear and MEOWs, the Hencky strain is defined as $\alpha t$. However, for the Weissenberg number we consider the projected material element's effective extension rate $\alpha_{\mathrm{eff}}=\dot\gamma\sigma_{xy}/\Delta\sigma$, as introduced by King and McKinley \cite{king2026kinematic}, leading to $\mathrm{Wi}=\alpha_{\mathrm{eff}}\tau$. This rate-projection idea was also conceptualized by \citet{pasquali2002free} (Eq. 33) and \citet{kwan2001experimental} (Eq. 13) but the projection direction in both cases was not elegantly written in form of the stress components, as done by \citet{king2026kinematic} most recently.  For this UCM model, MEOWs follow steady planar extension at a constant $\mathrm{Wi}=2/3$ exactly for all Hencky strains. This can be directly explained with Eq. \eqref{MEOWs:1}. 

By contrast, notice that the exponential shear waveform (orange diamonds in Fig. \ref{Fig:1}(b)) overshoots the intended target $\mathrm{Wi}=2/3$ throughout. As previously mentioned, this unsteady effective Weissenberg number arises from the exponential shear waveform---which only matches the elongation ratio of the material element, corresponding to the characteristic angle of $\chi$ (Fig. \ref{Fig:1}(a)). This $\chi$ angle is not the same as the characteristic angle of the stress tensor $\theta$ in the non-affine limit, as is discussed in Kroo \textit{\textit{et al.}}, 2025. \cite{kroo2025unifying}.

In the vast majority of frame-invariant constitutive closures, e.g., UCM, FENE-P, and FENE-CR, the principal direction of the tensile stress is the same as the principal stretching direction of the polymer conformation tensor (also shown in Fig. \ref{Fig:1}(a)). Because of this mapping (i.e., generally the microstructure is aligned with the maximal tensile stress), our approach of matching the stress evolution also directly implies that we are controlling the stretching rate along the polymer backbone axis (say, in viscoelastic polymer solutions). Because exponential shear does not follow the actual stress evolution of true planar extension, the evolution of local micro-structural dynamics may also be prone to deviate between the two strain histories in time.

The comparison between exponential shear (Eq. \eqref{ES:1}) and MEOWs (Eq. \eqref{MEOWs:1}) for the same set of Weissenberg numbers $\mathrm{Wi}=\alpha\tau$ in terms of both shear rate $\dot\gamma$ and shear strain amplitude $\gamma$ have been shown in Fig. \ref{Fig:1}(c) and (d), respectively, with $\tau$ the relaxation time of the material. Comparing both shear protocols with the same nominal Hencky strain $\varepsilon=\alpha t$, we can clearly notice that all MEOWs fall beneath ES. At high Weissenberg numbers (with upper-convected Maxwell closure), MEOWs and ES collapse onto the same waveform, as the material approaches the affine, Neo-Hookean limit. 

To analyze the material response to MEOWs, the appropriate material function for the transient extensional viscosity collapses simply to:
\begin{equation}
    \eta^+_{\mathrm{MEOWs}}=\frac{\Delta\sigma}{\alpha}
\end{equation}
requiring no corrections. This is in contrast to the extensive post-corrections in exponential shear with a rate factor (RF), \cite{kroo2025unifying} namely $\eta^+_{ES}=\Delta\sigma/\mathrm{RF}$ if projecting the entire transient response---or (if concerned only with steady state response characterization) by calculating the simpler effective stretching rate $\eta^+_{ES}=\Delta\sigma/\alpha_{\text{eff}}$, as discussed in \citet{king2026new}.

\section{The inverse problem and Practicalities of Waveform Error} 

\begin{figure*}[ht!]
    \centering
    \includegraphics[width=\textwidth]{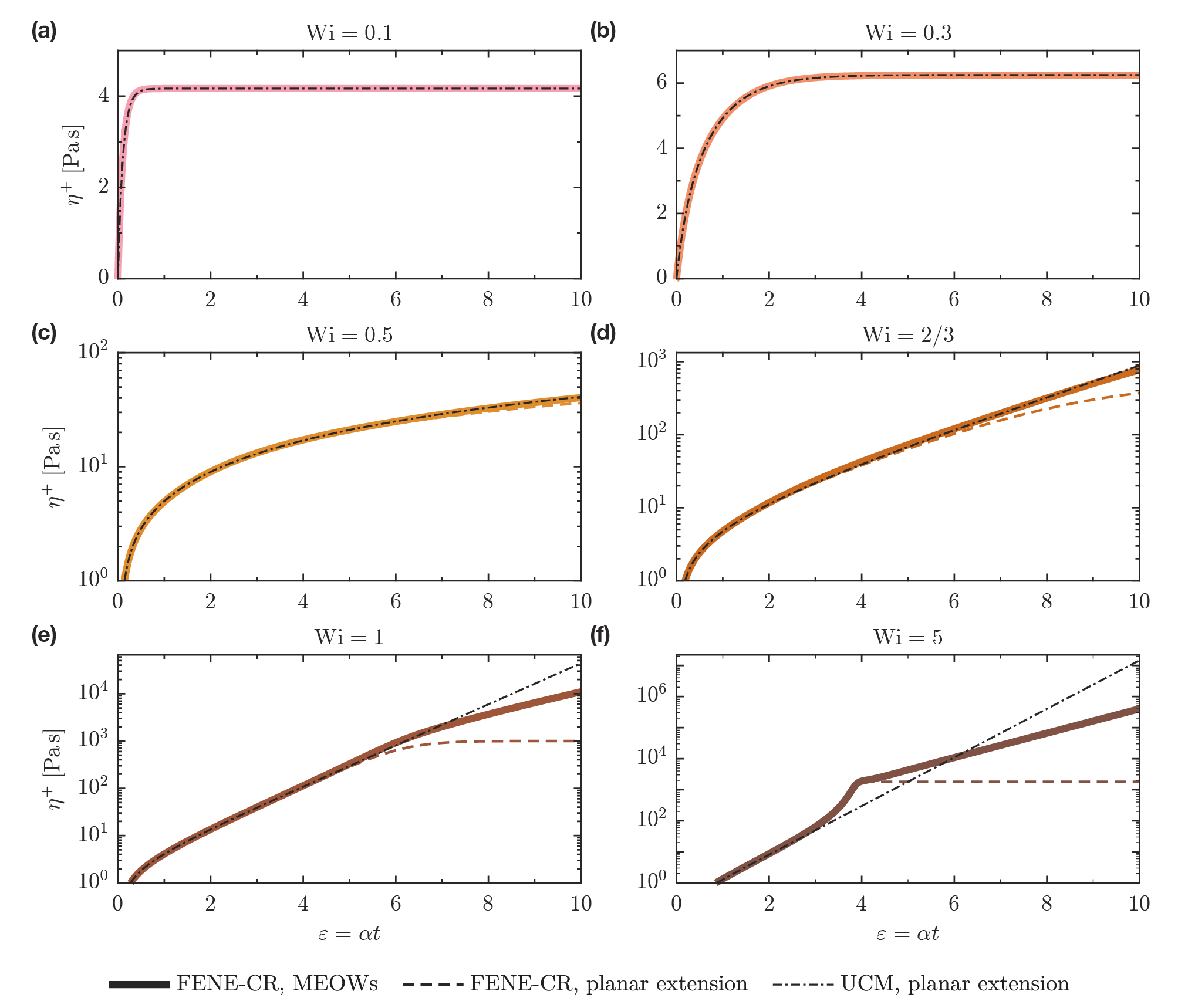}
    \caption{\textbf{Capturing finite extensibility with MEOWs and error induced from UCM-constitutive closure}. Each panel compares the response of an initially relaxed FENE-CR synthetic ``model fluid'' driven by an analytical approximation to the UCM-designed MEOWs (colored solid) with the direct planar-extension responses of FENE-CR (colored dashed) and UCM (black dash-dotted) at the same prescribed rate $\alpha=\mathrm{Wi}/\tau$. The extensional viscosity obtained from MEOWs is $\eta_{\text{MEOWs}}^+=\Delta\sigma/\alpha=\sqrt{N_{1}^2+4\sigma_{xy}^2}/\alpha$. In planar extension, $\eta_{\text{PE}}^+=\Delta\sigma/\dot\varepsilon$, with $\dot\varepsilon=\alpha$. The three predictions nearly coincide at low $\mathrm{Wi}$. At $\mathrm{Wi}=1$ and $5$, the FENE-CR planar response approaches a plateau while its MEOWs response continues to grow. Calculations use $L^2=1000$ for FENE-CR, $\tau=1\,\mathrm{s}$ and $\eta_p=1\,\mathrm{Pa\,s}$.}
    \label{Fig:2}
\end{figure*}

The accuracy of MEOWs to faithfully reproduce the response of steady planar extension is (unsurprisingly) influenced strongly by how representative the constitutive model is of the material. The waveform construction is therefore a balance between model accuracy and practical considerations associated with interfacing with current rheometry software and instrumentation. In principle, more sophisticated constitutive models (such as FENE-CR\cite{chilcott_creeping_1988}, Rolie-Poly\cite{likhtman2003simple}, or even data-driven models such as rheological universal differential equations (RUDEs) \cite{lennon2023scientific}) could be used to construct MEOWs. Here we critically examine our use of the upper-convected Maxwell model to investigate closure error with the simplest possible model for quasi-nonlinear viscoelasticity.   

\subsection{Closure Error from assuming an Upper-Convected Maxwell model for waveform construction}

In this section, we assume an upper-convected Maxwell (UCM) model as a convenient (and frame-invariant) baseline model for polymer solutions for waveform design. UCM is advantageous because it leads to an exact analytical waveform expression, shown as Eqs. \eqref{MEOWs} and \eqref{stressRatio}. However, this constitutive model does not capture the finite extensibility effect of real polymer solutions, which is one of the central phenomena quantified and studied in strong flow experiments. We examine the ``error'' associated with designing the waveform with UCM, and then using this (approximated) waveform to measure material response on a more realistic material that exhibits finite extensibility (Fig. \ref{Fig:2}).    

In order to illustrate this error induced by assuming UCM, we simulate the response of a more realistic material using the FENE-CR model \cite{chilcott_creeping_1988}, which incorporates the finite extensibility effect and (as it is an extension to the UCM) is also quasi-nonlinear, producing a positive first normal stress difference. The constitutive relationship for FENE-CR reads
\begin{equation}
    \boldsymbol{\sigma}+\tau\overset{\triangledown}{\left(\frac{\boldsymbol{\sigma}}{f}\right)}=\eta_p\dot{\boldsymbol{\gamma}},
\end{equation}
where $f=\frac{L^2+(\tau/\eta_p)\,\mathrm{tr}\,(\boldsymbol{\sigma})}{L^2-3}$, and $L^2$ is the dimensionless extensibility parameter. As shown in Fig. \ref{Fig:2}, we apply the analytical waveform approximation (discussed in the next subsection and appendix) to the UCM-designed MEOWs to an initially relaxed FENE-CR fluid with the same relaxation time and polymeric viscosity. We compare the resulting material response in terms of transient extensional viscosity (UCM MEOWs on FENE-CR, colored solid curves), with both the steady planar extension response of the FENE-CR fluid (colored dashed curves) and the UCM fluid (black dash-dotted curves). The three results nearly coincide at low Wi, specifically $\mathrm{Wi}\leq1/2$ (Fig. \ref{Fig:2}(a--c)), since the polymer does not go through the coil-stretch transition. However, at larger Wi (Fig. \ref{Fig:2}(d--f)), though the three responses are still nearly the same at small Hencky strains, the responses of the FENE-CR fluid in MEOWs and PE do deviate at large Hencky strains, with PE response approaching a plateau and MEOWs response continuing to increase slightly, as shown in Fig. \ref{Fig:2}. However, the change in the slope of $\eta^+$ on the semi-log axis plot still indicates the material response of finite extensibility of a FENE-CR fluid, probed with a UCM-derived MEOW. This finite-extensibility plateau is clearest at higher Wi in this synthetic data. This waveform error shown here is a conservative worst-case scenario, and could be avoided entirely by using a more sophisticated constitutive closure to construct the MEOW.  

\subsection{Error from integration}
Practically, arbitrary waveform functions on strain-controlled rheometers, such as ARES-G2 and ARES-G3 by TA Instruments, can conduct MEOW experiments. However, a complication (as of now) is that the TRIOS software only accepts shear strain amplitude input for ``Arbitrary Wave'' functionality, which requires us to integrate the shear-rate waveform to obtain the strain waveform. However, unlike the shear-rate waveform, which has an exact analytical expression in UCM Eqs. \eqref{MEOWs} and \eqref{stressRatio}, the shear-strain waveform does not have an exact general analytical expression, even for the simplest UCM model. We have approximated this integral through asymptotic analysis, and attempted to minimize the error induced by this approximation. A detailed discussion of shear strain waveform integration, asymptotic analysis and error induced is included in the appendix.

\begin{figure*}[ht!]
    \centering
    \includegraphics[width=\textwidth]{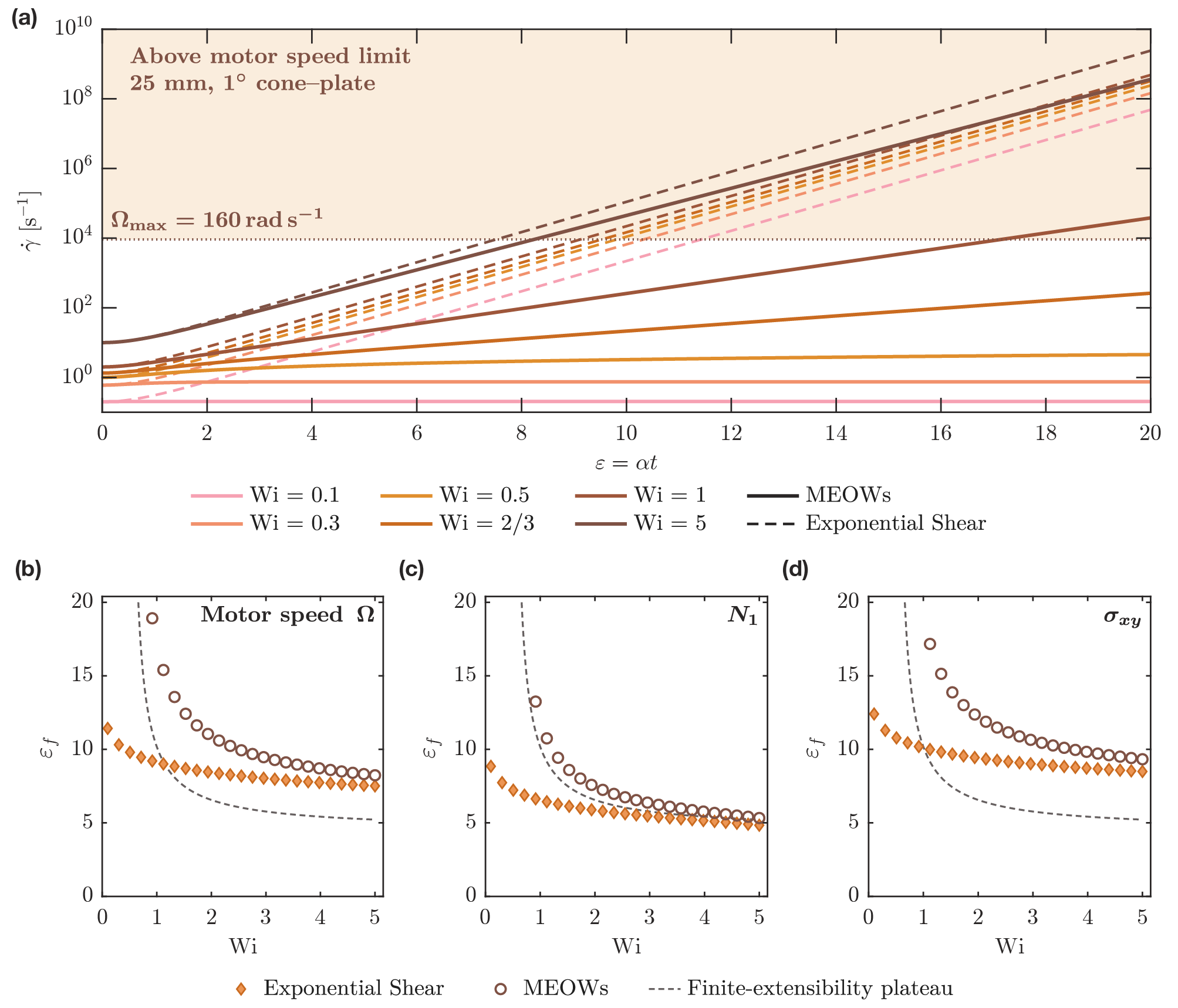}
    \caption{\textbf{Rheometer limits for exponential shear and MEOWs.} (a) Imposed shear rate versus Hencky strain $\varepsilon=\alpha t$ at $\mathrm{Wi}=\alpha\tau=0.1,\,0.3,\,0.5,\,2/3,\,1,$ and $5$ for MEOWs (solid) and exponential shear (dashed). Shading marks rates above the \emph{practical} motor limit of $160\,\mathrm{rad\,s^{-1}}$ ($9.17\times10^3\,\mathrm{s^{-1}}$ for the $25\,\mathrm{mm}$ diameter, $1^\circ$ cone-plate). (b--d) Diamonds (exponential shear) and open circles (MEOWs) mark the final strain $\varepsilon_{f}$ at which each protocol reaches (b) the motor limit, (c) axial-force limit of $20\,\mathrm{N}$ ($N_1=81.49\,\mathrm{kPa}$), or (d) torque limit of $200\,\mathrm{mN\,m}$ ($\sigma_{xy}=48.89\,\mathrm{kPa}$). Panels (c, d) use an initially relaxed FENE-CR polymer with $L^2=7500$, $\eta_{p}=1\,\mathrm{Pa\,s}$, and the same $\tau=1\,\mathrm{s}$ used to design MEOWs. Torque uses the total shear stress $\sigma_{xy}=\sigma_{xy,\,p}+\eta_{s}\dot\gamma$ with Newtonian solvent viscosity $\eta_{s}=1\,\mathrm{Pa\,s}$. For $\mathrm{Wi}\ge 1/2$, the dashed reference marks the first strain beyond which the FENE-CR planar polymer extensional viscosity stays within $1\%$ of its steady value. }
    \label{Fig:3}
\end{figure*}

\section{An extended experimental window of MEOWs vs. Exponential Shear: Instrument Limits }

Prior to conducting experiments, it is important to understand the limits of the instrument and geometry used and how the characteristics of the fluid of interest affect them (relaxation time, solvent viscosity). In other words, a fluid with a shorter relaxation time will reach the motor limit sooner than reaching finite extensibility, because larger Hencky strain rates will be required to achieve the same Wi in comparison to a fluid with a longer relaxation time: for example, a fluid with a relaxation time of \qty{1}{s} requires $\dot{\varepsilon}=0.5\,\mathrm{s}^{-1}$ to achieve $\mathrm{Wi} =1/2$, whereas a fluid with a relaxation time of \qty{5}{s} requires $\dot{\varepsilon}=0.1\,\mathrm{s}^{-1}$ to reach the same Wi. We have used both ARES-G2 and ARES-G3 strain-controlled rheometers to perform experiments, and we have found very similar \textit{practical} motor limits for both instruments (\qty{160}{rad\,s^{-1}}). As shown in Fig. \ref{Fig:3}(a), the use of MEOWs (solid lines) versus exponential shear (dashed lines) waveforms allows for an expanded experimental window, especially for moderate Wi ($0<\mathrm{Wi}\leq1$), where Hencky strains of $\sim20$ are comfortably achievable before reaching the motor speed limit for a model FENE-CR fluid with a relaxation time of \qty{1}{s}. When compared to exponential shear, one can reach final Hencky strains of $\sim10$ before reaching the motor speed ceiling for the example \qty{25}{mm}, \qty{1}{\degree} cone geometry shown. 

In order to observe finite extensibility with transient shear protocols like MEOWs (or exponential shear), the waveform (using the arbitrary wave option in TRIOS), as well as the final strain reached $\epsilon_f$, must be calculated \textit{a priori} to performing the experiment. These parameters are determined by determining the Hencky strain rate required for the desired Wi (relaxation time of fluid is also determined \textit{a priori}) as well as converting the maximum motor speed to a maximum shear rate by considering either the cone angle (cone and plate) or the height and radius (parallel plate) of the geometry used. These geometry-specific limit quantification are identical to those originally described by \citet{kroo2025unifying} in 2025, and later used by \citet{king2026new} for exponential shear protocols.

These geometry-specific limits (for any transient waveform) can be computed with the equations in appendix 6, per \citet{kroo2025unifying}.  

Fig. \ref{Fig:3}(b) shows that for MEOWs, the final Hencky strain $\varepsilon_f$ each waveform reaches before reaching the motor limit differs for MEOWs versus exponential shear. In moderate Wi regimes ($1/2\leq \mathrm{Wi} \leq 1$), exponential shear reaches the motor speed limit before the FENE-CR extensional viscosity plateau. 

On the contrary, the transducer normal stress limit and shear stress limit can only be checked \textit{a posteriori} through experiments on the tested sample. Here we show the simulated results for a sample FENE-CR with $L^2=7500$, $\tau=\qty{1}{s}$, and $\eta_p=\eta_s=\qty{1}{Pa\,s}$. We calculate the first time each physical quantity crosses the corresponding transducer limit of ARES-G2, with $F_{\text{max}}=\qty{20}{N}$ and $T_{\text{max}}=\qty{200}{mN\,m}$, with results shown in Fig. \ref{Fig:3}(c) and (d), respectively. We again notice, for this example a FENE-CR fluid driven with UCM-designed MEOWs versus with exponential shear, where all MEOWs  could reach corresponding finite extensibility before hitting the transducer normal force limit, while none of the exponential shear waveforms could achieve the same criterion. It is also similar for the total shear stress limit (with solvent viscosity included) and the motor speed limit. Because of the difference in the shape of the waveform, MEOWs hold a significant advantage over ES experimentally in the systematic study of finite extensibility of polymer solutions. 

When comparing across Fig. \ref{Fig:3}(b--d), we find that the normal stress difference is the limiting factor for this example FENE-CR fluid. However, we are able to reach finite-extensibility through MEOWs since all data for the final Hencky strain $\varepsilon_f$ lie above the corresponding FENE-CR extensional viscosity plateau.

\begin{figure*}
    \centering
    \includegraphics[width=\textwidth]{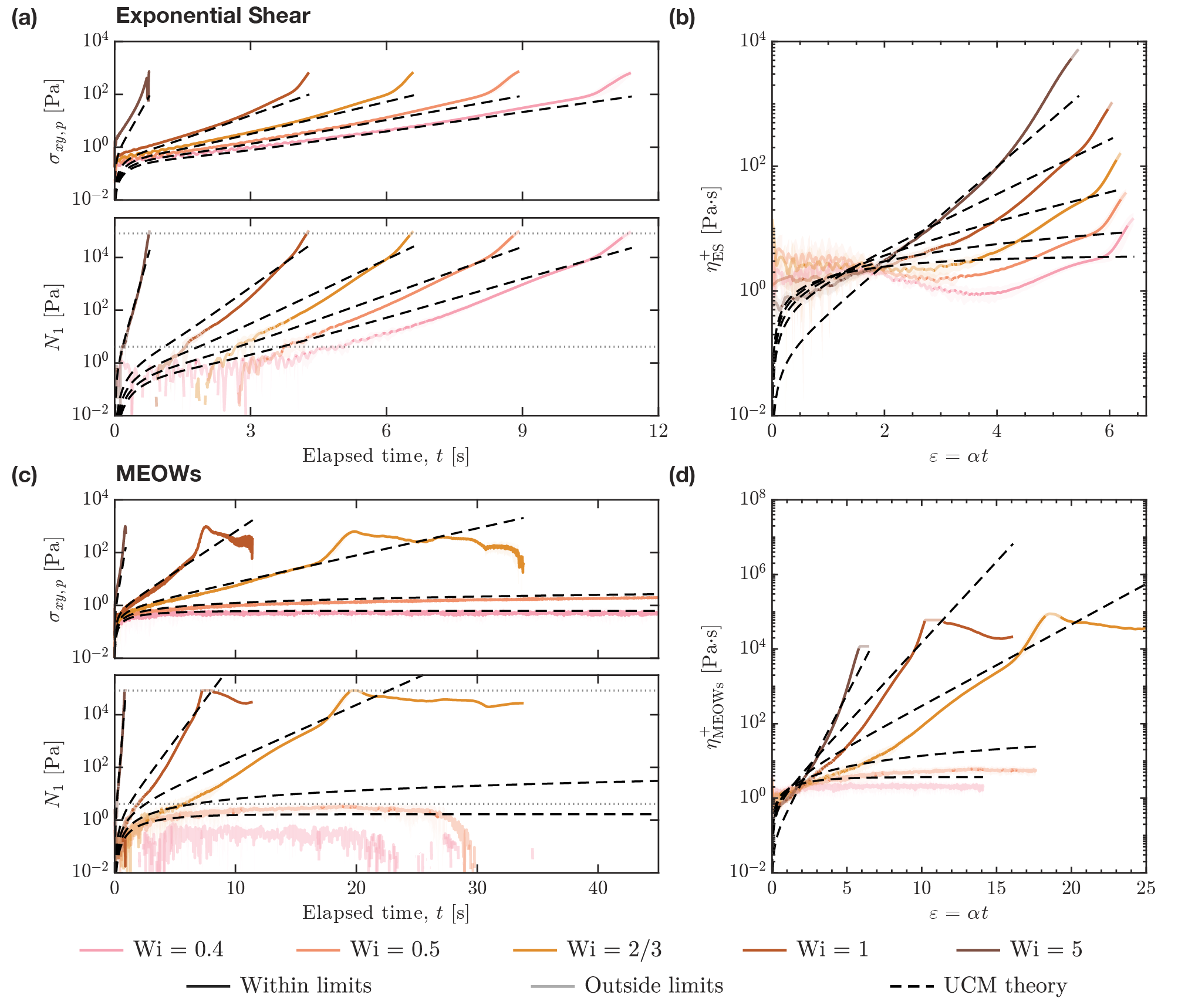}
    \caption{\textbf{Polymer stress and extensional viscosity in exponential shear and MEOWs.} (a, c) Experimental stresses (colored) of a $0.3\,\mathrm{wt}\%$ PIB Boger fluid and UCM predictions (dashed) for exponential shear (a) and MEOWs (c). The polymer shear stress $\sigma_{xy,\,p}$ is obtained by subtracting $\eta_s\dot{\gamma}$ from the measured total shear stress. Cubic Savitzky–Golay smoothing is applied to the stresses using windows of up to $0.10\,\mathrm{s}$ for $\sigma_{xy,\,p}$ and up to $0.50\,\mathrm{s}$ for $N_1$. (b, d) The principal stress difference is divided by the rate factor of Kroo \textit{\textit{et al.}} \cite{kroo2025unifying} in (b) or by the prescribed rate $\alpha$ in (d). Extensional viscosities are calculated for each repeat and then averaged. Dashed curves in (b, d) show the UCM startup viscosity in steady planar extension at $\dot\varepsilon=\alpha$. Parameters are $\tau=0.71\,\mathrm{s}$, $\eta_p=0.33\,\mathrm{Pa\,s}$, and $\eta_s=0.58\,\mathrm{Pa\,s}$, obtained from a generalized Maxwell fit of the small-amplitude oscillatory shear frequency sweep data. Shading spans $\pm1$ sample standard deviation across repeats. Faded segments mark out-of-range readings. Dotted lines in the $N_1$ plots mark the stresses corresponding to the $1\,\mathrm{mN}$ and $20\,\mathrm{N}$ axial-force limits. All experiments here were performed on an ARES-G3 with a \qty{25}{mm}, \qty{1.00694}{\degree} cone.}
    \label{Fig:4}
\end{figure*}

\section{Experimental Results: Reaching Finite Extensibility with MEOWs but not Exponential Shear}

Here we show how MEOWs enable characterization of real polymer solutions with a broader experimental window, consistently reaching finite extensibility, as exemplified in Fig.~\ref{Fig:4}. To conduct these experiments, we studied a 0.3 wt\% polyisobutylene (PIB) Boger fluid,\cite{more2023rod,boger1977demonstration} which we characterized with a SAOS frequency sweep and extracted the viscosity-averaged relaxation time ($\bar{\tau}_{\eta}$) with a five-mode generalized Maxwell model\cite{bird1977dynamics} (see appendix).  To show the experimental practicality of MEOWs, we also conducted exponential shear on the same PIB Boger fluid. For both exponential shear and MEOWs, we performed tests in triplicate ($n=3$) for each Weissenberg number, with careful reloading and trimming of the sample for each experiment. In Fig.~\ref{Fig:4}(a), we plot the experimental data for exponential shear: polymer shear stress (top), and normal stress difference (bottom) versus elapsed time. Both data and theory (dashed black lines) are in agreement. For Fig.~\ref{Fig:4}(b), the transient extensional viscosity material function was obtained by dividing the total principal stress by the Kroo-McKinley rate factor \cite{kroo2025unifying}, to project the transient response onto steady planar extension. For all Wi in Fig.~\ref{Fig:4}(b), there is an inflection point in the extensional viscosity that occurs at $\varepsilon_f\sim6$ for $\mathrm{Wi} = 0.4$ and shifts to the left as Wi increases. We hypothesize this feature may be due to either possible edge instabilities (given the more aggressive nature of the exponential waveform in comparison to both steady planar extension and MEOWs) or possibly some other transient effect arising from an interaction between the nonlinearities close to finite extensibility and the unsteady nature of exponential shear flow. We do observe, however, a change in slope from approximately zero to increasingly positive (as we would expect in a steady planar extensional flow), noting that the minor downward-shifting slopes for $\mathrm{Wi} = 0.4,\, 0.5$ are plausibly either caused by tumbling-effects or by shear thinning in the fluid, for which the Kroo-McKinley rate factor cannot correct, as it is based off of a UCM fluid.\cite{kroo2025unifying,bird1977dynamics}

In Fig.~\ref{Fig:4}(c), we plot the experimental data for MEOWs: polymer shear stress (top) and normal stress difference (bottom) versus elapsed time, noting that for $\mathrm{Wi} = 0.4,\,0.5$, the normal stress signal falls below the minimum detectable value (horizontal dotted lines). Otherwise, the experimental data are in agreement with predicted UCM curves. In Fig.~\ref{Fig:4}(d), we obtain the extensional viscosity material function by dividing the total principal stress by the prescribed rate ($\alpha$). When comparing the horizontal axes of Fig.~\ref{Fig:4}(b) with Fig.~\ref{Fig:4}(d), it is apparent that pre-correcting the waveform allows for over two times the range in Hencky strain in MEOWs versus exponential shear. As a result of this increased range of Hencky strain, we observe a plateau in extensional viscosity for $\mathrm{Wi} = 2/3$, $1$ and $5$, characteristic of finite extensibility, which has, to our knowledge, never previously been observed in a torsional rheometer (and would typically require a filament stretching rheometer to observe this effect at different Wi). 

\begin{figure*}
    \centering
    \includegraphics[width=\textwidth]{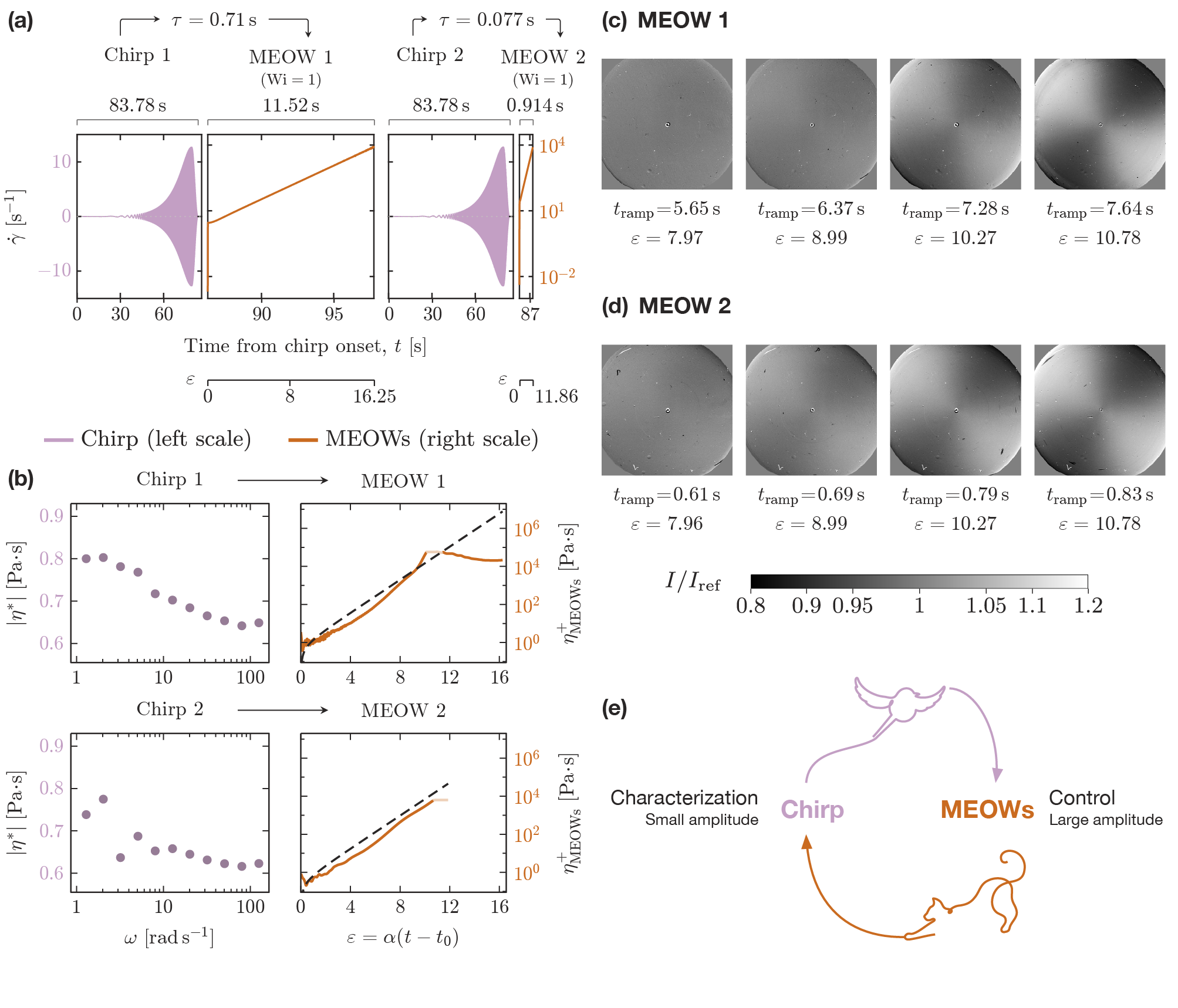}
    \caption{\textbf{Chirp characterization and MEOWs control (chain scission example).} (a) Measured shear rate during a 10\%-strain chirp (lavender, left scale) followed by a MEOW ramp (orange, right scale) at $\mathrm{Wi}=1$, with design relaxation times of 0.71 and $0.077\,\mathrm{s}$ for MEOW 1 and MEOW 2, respectively. Each clock starts at chirp onset. The axis beneath each ramp gives the nominal Hencky strain $\varepsilon=\alpha(t-t_0)$, where $t_0$ is ramp onset. (b) Each chirp gives the complex viscosity magnitude $|\eta^\ast|$ versus angular frequency $\omega$ (circles). The corresponding MEOWs polymer extensional viscosity $\eta^+_{\mathrm{MEOWs}}$ (orange) is compared with the UCM prediction for startup planar extension (dashed).  Faded segments mark the brief regions of the \qty{20}{N} normal-force limit. (c, d) Birefringence images of MEOW 1 and MEOW 2 during the waveforms, respectively. Each pixel’s intensity is divided by the median over early reference frames from the same trial. Frames are aligned based on the Hencky strain, with time relative to MEOWs onset. (e) Inspired by pump--probe procedures in the literature, we use this feedback control loop that performs characterization and actuation in a control cycle while the fluid adapts. }
    \label{Fig:5}
\end{figure*}

It should be noted that the same PIB Boger fluid batch was used in various previous recent studies and has exhibited signs of aging, so these experimental data should not be quantitatively compared to prior literature; specifically, we observed an increase in surface tension from 10.9 (2023)\cite{kroo2025unifying} to 30.7 (2025) mN/m\cite{peng_pocketcaber_2026} to \qty{31.8}{mN/m} in this work (2026) over a 3-year period, all with measurements conducted on DataPhysics DCAT25 tensiometer using a Wilhelmy plate attachment. The small-amplitude behavior of the sample in SAOS is observed to remain approximately constant over this period, while the large-amplitude behavior in capillary-driven extensional flow\cite{peng_pocketcaber_2026} appears qualitatively different from the early studies.\cite{kroo2025unifying}

\section{Sequences of MEOWs and Chirps to control molecular architecture}
This technique of performing coil-stretch on molecules in the bulk immediately enables the design of multi-cycle directed assembly of polymeric liquids (through precision sequences of stretch to perform more sophisticated functions on the material). In Fig. \ref{Fig:5}(a), we demonstrate such a sequence to perform cyclic stretches at approximately the same Weissenberg number with a feedback loop---to account for the systematic, irreversible mutation of the sample. In this case, this systematic mutation we study is the flow-induced chain-scission of the PIB Boger fluid when held at a finite-extensibility plateau, which causes a dramatic reduction in the relaxation time with each subsequent stretch (cycle 1: $0.71$ s, cycle 2: $0.077$ s; see appendix). Here we use small-amplitude ($\gamma = 10\%$) optimally windowed chirps\cite{geri_time-resolved_2018, das2026influence} to determine an estimate of the relaxation time (and therefore a prediction for the behavior of $\theta(t)$), for the purpose of constructing the subsequent MEOW at the same target Weissenberg number. The concept of switching between high amplitude ``pump'' and low amplitude ``probe'' signals does already have precedent in the literature.\cite{beyer2025shear} However, in the case of MEOWs, this probe cycle is particularly critical---not just to determine the critical Hencky strain rate of the following cycle---but also to adjust the shape of the waveform itself to account for the non-affinity between material elements (when $\chi$ and $\theta$ are no longer collinear). We leverage this concept to systematically and cyclically control the principal stress history in the material to mimic the time history of sequences of ideal steady planar extensions (at a chosen Wi), while simultaneously measuring the full transient response. The material response is shown in Fig. \ref{Fig:5}(b), where the transient extensional viscosity is shown in response to sequential chirp-MEOW-chirp-MEOW waveforms. The sample is not removed from the rheometer between waveforms. 
To investigate whether this drop in relaxation time is truly a material property (hypothesized to be caused by a nanoscale structural mutation due to chain scission) and not, for example, sample ejection or some other experimental artifact coming from the contact line, the sample was simultaneously imaged in a polarization-sensitive full-field imaging system built onto the rheometer (Fig. \ref{Fig:5}(c--d)). This custom instrument was developed by Ganugapati, Herring and Kroo (2026) \cite{kroo2026patent, kumar_paper} and uses a transparent cone on one side of the sample and a mirror on the other to visualize and measure stress-optic relationships on a separated motor-transducer rheometer in cone and plate geometry. The pattern encodes both information on the anisotropy and the state of stress in the material, as described in more detail in Ganugapati \textit{et al.} (2026). The observed two-lobed optical pattern (Fig. \ref{Fig:5}(d) is due to the coherent interference of electric fields from the sample (when polymers are aligned and stretched to induce birefringence) and the custom optical setup, as reported in detail by Ganugapati \textit{et al.} (2026). Qualitatively in our MEOW-chirp sequences, the pattern shows a very similar material response to polarized light at the same Hencky strain amplitudes (despite vastly different material properties between the two cycles in panels (c) and (d)). This experiment also clearly depicts that the sample is homogeneous and free of edge-fracture or other secondary flows that might be indicators of experimental artifacts (features which are visible with this instrument). This points to the concept that in this sequence of CHIRP 1-MEOW 1-CHIRP 2-MEOW 2-etc., we are truly achieving our target of selecting the same constant Weissenberg number for each cycle ($\textrm{Wi} = 1$). In this example, the waveform amplitude and shape both change in response to how the sample mutates, to perform the very simple target operation of repeated coil-stretch at a constant Weissenberg number, using feedback control to adapt the waveform as the nanoscale structure mutates.  

We envision MEOWs and MEOW-CHIRP sequences to be useful to the broader community for precisely controlling and characterizing the dynamics of polymeric liquids for numerous applications across the field of physicochemical hydrodynamics.   

\section{Acknowledgment}

LK would like to acknowledge the PIB Boger fluid used in this study was leftover sample from a prior collaboration with the Non-Newtonian Fluids lab at MIT (Prof. Gareth McKinley) on the PocketCaBER project (\citet{peng_pocketcaber_2026}; its composition and properties are described in more detail there). It was originally made in collaboration with Dr. Eugene Pashkovski from Lubrizol Corp. and Dr. Rishabh More.

The co-authors solemnly acknowledge the following felines for inspiration for the title of this manuscript: Zizou, Tule, Maguito, Pepper, Quincy, Lucy; as well as Dabao, Xiaobao and the other many cats of Peking University.  

Note: The co-authors \textbf{derived all equations in this manuscript without the use of AI tools, with one narrow exception in appendix A for Eqs. \eqref{GapDesign:1} and \eqref{GapDesign:2}}, which are the forms to approximately stitch together our human-derived early-time asymptotics with the human-derived late-time asymptotics to put the waveform practically into the rheometer for intermediate Weissenberg number, while keeping waveform error under 5\%. We anticipate for future TA-instruments TRIOS software releases, these equations may be unnecessary if future Arbitrary Wave functionalities allow for strain rate as an input in the software (instead of strain).    

\section{Contributions}
ZP, CBM and LK conceptualized the project. ZP and LK derived the MEOW waveform.  CBM and LK designed and led the experiments. ZP, CBM, SSKG, SW and LK performed data collection. ZP, CBM, SSKG, SW and LK analyzed the data and wrote the manuscript. ZP, CBM, SSKG, SW, TE and LK edited the manuscript. 

\appendix

\section{Equations and derivations}

\subsection{Derivation of MEOWs with UCM}

The stress tensor in planar extension is
\begin{equation}
    \bm{\sigma}=
    \begin{bmatrix}
        \sigma_{1} & 0 & 0\\
        0 & \sigma_{2} & 0\\
        0 & 0 & \sigma_{3}
    \end{bmatrix}.
\end{equation}
The stress tensor in shear is
\begin{equation}
   \bm{\sigma}=
   \begin{bmatrix}
        \sigma_{xx} & \sigma_{xy} & 0\\
        \sigma_{yx} & \sigma_{yy} & 0\\
        0 & 0 & \sigma_{zz}
    \end{bmatrix}.
\end{equation}
The universal baseline of viscoelastic constitutive models, the upper-convected Maxwell (UCM) model, reads
\begin{equation}
    \boldsymbol{\sigma}+\tau\overset{\triangledown}{\boldsymbol{\sigma}} = \eta_p\dot{\boldsymbol{\gamma}}.
\end{equation}
Planar extensional flow based on UCM leads to
\begin{equation}
    \frac{\mathrm{d}(\sigma_1+\sigma_2)}{\mathrm{d}t}=2\dot\varepsilon\left(\sigma_1-\sigma_2\right)-\frac{\sigma_1+\sigma_2}{\tau}.
    \label{UCM:PE}
\end{equation}
Shear flow based on UCM ($\sigma_{yy}$ is trivially solved to be 0) leads to
\begin{subequations}
\begin{gather}
    \frac{\mathrm{d}\sigma_{xx}}{\mathrm{d}t}=2\dot{\gamma}\,\sigma_{xy}-\frac{\sigma_{xx}}{\tau},\label{UCM:Shear1}\\
    \frac{\mathrm{d}\sigma_{xy}}{\mathrm{d}t}=\frac{\eta_p\dot{\gamma}}{\tau}-\frac{\sigma_{xy}}{\tau}.
\end{gather}
\end{subequations}
Matching the principal stresses of the two stress tensors,
\begin{subequations}
\begin{equation}
    \sigma_{xx}+\sigma_{yy}=\sigma_{1}+\sigma_{2},
\end{equation}
\begin{equation}
    \sigma_{xx}\,\sigma_{yy}-\sigma_{xy}^2=\sigma_{1}\sigma_{2}.
\end{equation}
\end{subequations}
With $\sigma_{yy}$ equaling zero, by comparing Eqs. \eqref{UCM:PE} and \eqref{UCM:Shear1}, we obtain
\begin{equation}
    \dot{\gamma}(t)=\frac{\dot{\varepsilon}(\sigma_1-\sigma_2)}{\sqrt{-\sigma_1\sigma_2}}.
\end{equation}
With a prescribed $\dot\varepsilon=\alpha$, this, after rearranging, gives us Eq. \eqref{MEOWs}. We note that we used this method to derive MEOWs in the first place, and later generalized MEOWs to the simpler version in the main text that uses $\theta$ (see the next subsection).

\subsection{Comparison between MEOWs and exponential shear}

The shear rate form of MEOWs and exponential shear (ES) share the same hyperbolic cosine form, but use different arguments, shown as
\begin{subequations}
    \begin{align}
        \frac{\dot\gamma_{\mathrm{\ MEOWs}}}{2\alpha} &= \cosh\left[\frac{1}{2}\ln\left(-\frac{\sigma_1}{\sigma_2}\right)\right];\\
        \frac{\dot\gamma_{\mathrm{\ ES}}}{2\alpha} &= \cosh\left(\varepsilon\right),
    \end{align}
\end{subequations}
where $\varepsilon=\alpha t$. We will show in the following that this is due to tracking different angle evolutions in shear of viscoelastic complex fluids.

In shear, Lodge \cite{lodge1964elastic} shows that the stretch of a material element is
\begin{equation}
    \lambda_{\text{shear}}=\cot\chi,
\end{equation}
where $\chi(t)$ is the angle between the principal axis of the Finger strain tensor corresponding to the largest eigenvalue and the flow direction. Exponential shear matches the stretch of the material element with steady planar extensional flow, $\lambda_{\text{ES}}=e^\varepsilon$. This leads to
\begin{equation}
    \frac{\dot\gamma_{\mathrm{\ ES}}}{2\alpha} = \cosh\left[\ln\left(\cot\chi\right)\right] = \frac{1}{\sin2\chi}.
\end{equation}

For the shear stress tensor, if we denote the angle between the principal axis of the tensile stress $\sigma_{1}$ and the flow direction by $\theta$, we then have $\sigma_1 = \sigma_{xx}\cos^2\theta + 2\sigma_{xy}\sin\theta\cos\theta + \sigma_{yy}\sin^2\theta$. With $\sigma_{yy}=0$, we have alreday obtained that $\sigma_{xx}=\sigma_1+\sigma_2$ and $\sigma_{xy}=\sqrt{-\sigma_1\sigma_2}$ in MEOWs. Plugging these in, we obtain
\begin{equation}
    \sqrt{-\frac{\sigma_1}{\sigma_2}}\tan\theta+\sqrt{-\frac{\sigma_2}{\sigma_1}}\cot\theta=2.
\end{equation}
Solving $\sqrt{-\sigma_1/\sigma_2}$ as a function of $\theta$ yields $\sqrt{-\sigma_1/\sigma_2}=\cot\theta$ ($0<\theta<\frac\pi2$). This leads to
\begin{equation}
    \frac{\dot\gamma_{\mathrm{\ MEOWs}}}{2\alpha} = \cosh\left[\ln\left(\cot\theta\right)\right] = \frac{1}{\sin2\theta}.
\end{equation}
Unlike $\chi$, this $\theta$ is material dependent. This explains why MEOWs should be obtained with a specific constitutive model. On the other hand, we can test if one material fits a specific constitutive model by applying the corresponding MEOWs designed with this constitutive model.

\begin{figure*}[ht!]
    \centering
    \includegraphics[width=\textwidth]{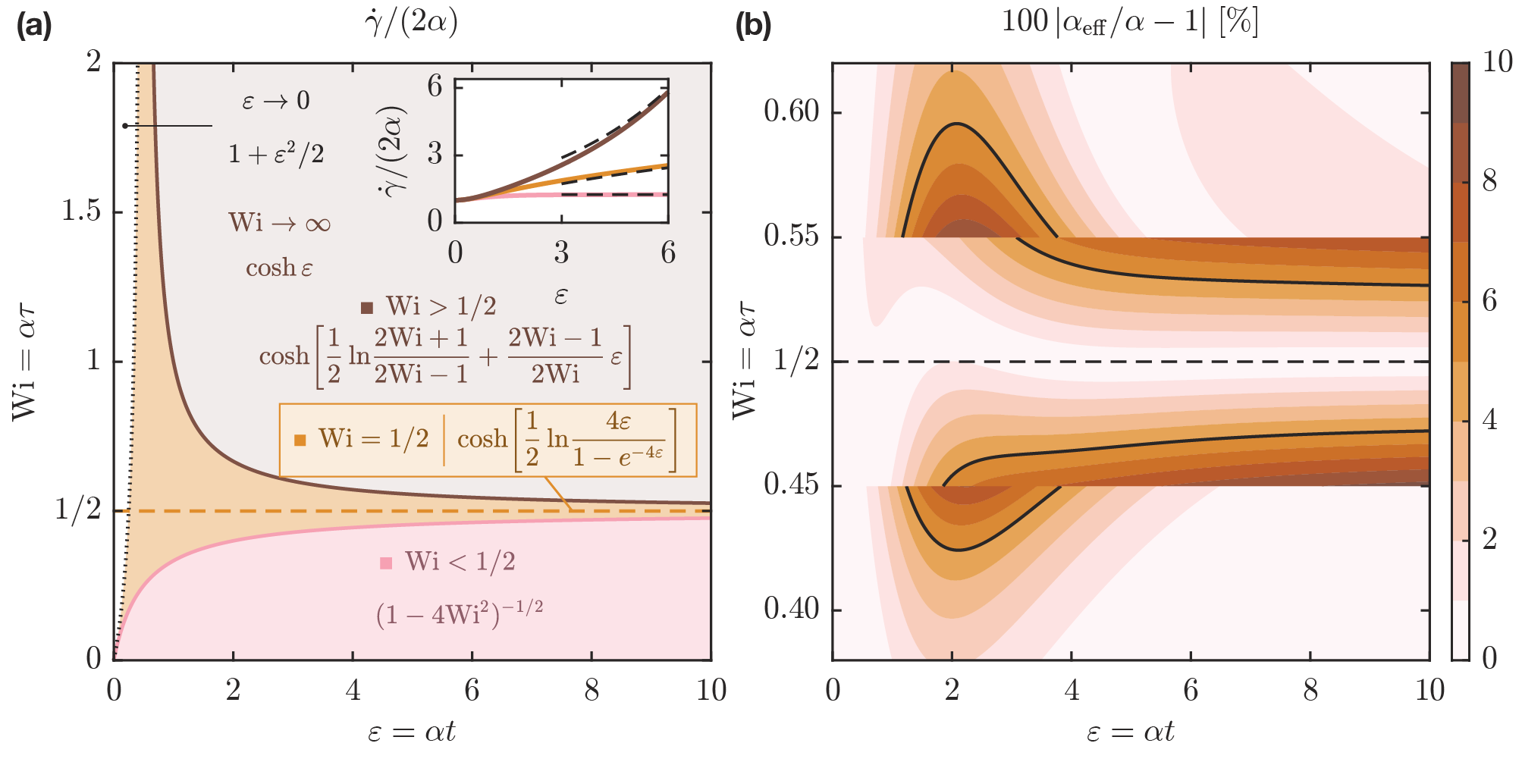}
    \caption{\textbf{Asymptotic shear rates and transient accuracy of UCM-designed MEOWs.} (a) At startup, $\dot{\gamma}/(2\alpha)=1+\varepsilon^2/2+\mathcal{O}(\varepsilon^3)$ for every fixed $\mathrm{Wi}=\alpha\tau>0$. Pink and dark brown mark the subcritical and supercritical late-strain regimes. The gold band spans $\frac{\mathrm{Wi}}{1+2\mathrm{Wi}}\leq\varepsilon\leq\frac{\mathrm{Wi}}{|1-2\mathrm{Wi}|}$ (the compressive stress reaches 63\% of its plateau at the dotted boundary, and the tensile exponent reaches unit magnitude at the solid boundary). The horizontal dashed line marks $\mathrm{Wi}=1/2$. In the inset, solid curves give exact rates at $\mathrm{Wi}=0.3,\,1/2,\,2/3$. Dashed curves show the corresponding plateau, $\sqrt{\varepsilon}$ law, and shifted-$\cosh$ approximation. At fixed strain, the high-$\mathrm{Wi}$ limit recovers exponential shear. (b) Instantaneous percentage error $100\,|\alpha_{\mathrm{eff}}/\alpha-1|$ for the approximate waveforms applied to an initially relaxed UCM polymer. Solid black contours mark 5\% error.}
    \label{Fig:S1}
\end{figure*}

\subsection{Asymptotic analysis and various derivations}

\subsubsection{Early-time behavior of all MEOWs}
At early times, $\varepsilon\rightarrow0$. The stress ratio has the limit
\begin{equation}
    \lim_{\varepsilon\rightarrow0}-\frac{\sigma_1}{\sigma_2} = \lim_{\varepsilon\rightarrow0} \frac{\left(1+2\mathrm{Wi}\right)\left[1-\exp\left(-\frac{1-2\mathrm{Wi}}{\mathrm{Wi}}\varepsilon\right)\right]}{\left(1-2\mathrm{Wi}\right)\left[1-\exp\left(-\frac{1+2\mathrm{Wi}}{\mathrm{Wi}}\varepsilon\right)\right]} = 1.
\end{equation}
Subsequent Taylor expansion of this stress ratio at $\varepsilon=0$ to the first order gives
\begin{equation}
    -\frac{\sigma_1}{\sigma_2}=1+2\varepsilon+\mathcal{O}\left(\varepsilon^2\right).
\end{equation}
The natural logarithm of the stress ratio can then be approximated at $\varepsilon=0$ as
\begin{equation}
    \ln\left(-\frac{\sigma_1}{\sigma_2}\right)=2\varepsilon+\mathcal{O}\left(\varepsilon^2\right).
\end{equation}
Therefore, the early-time behavior of MEOWs at arbitrary $\mathrm{Wi}$ is
\begin{equation}
\begin{aligned}
    \frac{\dot{\gamma}}{2\alpha}
    &=\cosh\left[\frac{1}{2}\ln\left(-\frac{\sigma_1}{\sigma_2}\right)\right] \\
    &= 1 + \frac{\ln^2\left(-\frac{\sigma_1}{\sigma_2}\right)}{8} + \mathcal{O}\left(\ln^4\left(-\frac{\sigma_1}{\sigma_2}\right)\right) \\
    &= 1+\frac{1}{2}\varepsilon^2+\mathcal{O}\left(\varepsilon^3\right).
\end{aligned}
\end{equation}
Integration of $\dot\gamma$ with respect to time leads to
\begin{equation}
    \gamma=2\varepsilon+\frac13\varepsilon^3+\mathcal{O}\left(\varepsilon^4\right).
\end{equation}

\subsubsection{Weissenberg-number-dependent late-time behavior and approximation of MEOWs}

For $\mathrm{Wi}\ll\frac12$, at late times, $\varepsilon\rightarrow+\infty$. The stress ratio has limit
\begin{equation}
\begin{aligned}
    \lim_{\varepsilon\rightarrow+\infty}-\frac{\sigma_1}{\sigma_2} 
    &= \lim_{\varepsilon\rightarrow+\infty} \frac{\left(1+2\mathrm{Wi}\right)\left[1-\exp\left(-\frac{1-2\mathrm{Wi}}{\mathrm{Wi}}\varepsilon\right)\right]}{\left(1-2\mathrm{Wi}\right)\left[1-\exp\left(-\frac{1+2\mathrm{Wi}}{\mathrm{Wi}}\varepsilon\right)\right]} \\
    &= \frac{1+2\mathrm{Wi}}{1-2\mathrm{Wi}}.
\end{aligned}
\end{equation}
This leads to the late-time behavior of MEOWs for $\mathrm{Wi}\ll\frac12$,
\begin{equation}
    \frac{\dot{\gamma}}{2\alpha} \simeq \cosh\left[\frac{1}{2}\ln \left(\frac{1+2\mathrm{Wi}}{1-2\mathrm{Wi}}\right)\right] = \frac{1}{\sqrt{1-4\mathrm{Wi}^2}}.
\end{equation}

On the other hand, for $\mathrm{Wi}\gg\frac12$, the limit $\lim_{\varepsilon\rightarrow+\infty}-\frac{\sigma_1}{\sigma_2}$ goes to infinity, but it has an asymptotic behavior of
\begin{equation}
   -\frac{\sigma_1}{\sigma_2} \simeq \frac{2\mathrm{Wi}+1}{2\mathrm{Wi}-1}\exp\left(\frac{2\mathrm{Wi}-1}{\mathrm{Wi}}\varepsilon\right).
\end{equation}
Furthermore, when the Weissenberg number is sufficiently large, we have $-\frac{\sigma_1}{\sigma_2}\simeq\exp\left(2\varepsilon\right)$. Generally, this leads to the late-time behavior of MEOWs for $\mathrm{Wi}\gg\frac12$,
\begin{equation}
    \frac{\dot\gamma}{2\alpha} \simeq \cosh\left[\frac{1}{2}\ln \left(\frac{2\mathrm{Wi}+1}{2\mathrm{Wi}-1}\right)+\frac{2\mathrm{Wi}-1}{2\mathrm{Wi}}\varepsilon\right],
\end{equation}
which will degenerate to $\frac{\dot\gamma}{2\alpha}\simeq\cosh\varepsilon$ for sufficiently large $\mathrm{Wi}$, corresponding to the conventional exponential shear.

$\mathrm{Wi}=\frac12$ leads to a singularity in UCM MEOWs, but gives a limit of
\begin{equation}
\begin{aligned}
    \lim_{\mathrm{Wi}\rightarrow\frac12}-\frac{\sigma_1}{\sigma_2} 
    &= \lim_{\mathrm{Wi}\rightarrow\frac12}\frac{1+2\mathrm{Wi}}{1-\exp\left(-\frac{1+2\mathrm{Wi}}{\mathrm{Wi}}\varepsilon\right)}\frac{1-\exp\left(-\frac{1-2\mathrm{Wi}}{\mathrm{Wi}}\varepsilon\right)}{1-2\mathrm{Wi}}\\
    &=\frac{4\varepsilon}{1-e^{-4\varepsilon}}.
\end{aligned}
\end{equation}
This leads to the exact expression of MEOWs for $\mathrm{Wi}=\frac12$,
\begin{equation}
    \frac{\dot\gamma}{2\alpha} = \cosh\left[\frac{1}{2}\ln \left(\frac{4\varepsilon}{1-e^{-4\varepsilon}}\right)\right].
\end{equation}
This is an accurate expression rather than an asymptote.

Other than $\mathrm{Wi}=\frac12$, for ``middle-range'' Weissenberg numbers (which enclose a range of targeted $\mathrm{Wi}$ of interest), merely late-time behavior is insufficient to capture the whole MEOW, so the approximation needs extra attention. We do this by ``stitching'' the early-time behavior and late-time behavior of MEOWs. Specifically, the late-time behavior causes an overshoot at start-up. We can then model the gap between the two behaviors using an exponentially decaying function, which leads to the approximation expression,
\begin{equation}
    \frac{\dot\gamma}{2\alpha} \approx \cosh\left(c+k\varepsilon\right)-(A+B\varepsilon)e^{-p\varepsilon},
    \label{GapDesign:1}
\end{equation}
where $c=\frac12\ln\left|\frac{1+2\mathrm{Wi}}{1-2\mathrm{Wi}}\right|$ and $k=\max\left(0,\,\frac{2\mathrm{Wi}-1}{2\mathrm{Wi}}\right)$. Parameters $A$, $B$, and $p>0$ are yet to be decided by the early-time behavior, namely $\left.\frac{\dot\gamma}{2\alpha}\right|_{\varepsilon=0}=1$, $\left.\frac{\mathrm{d}}{\mathrm{d}\varepsilon}\left(\frac{\dot\gamma}{2\alpha}\right)\right|_{\varepsilon=0}=0$, and $\left.\frac{\mathrm{d}^2}{\mathrm{d}\varepsilon^2}\left(\frac{\dot\gamma}{2\alpha}\right)\right|_{\varepsilon=0}=1$, which then lead to
\begin{subequations}
\begin{align}
    A&=\cosh c-1,\\
    B&=\sqrt{A(1+k^2)},\\
    p&=\frac{B-k\sinh c}{A},\\
\end{align}
\end{subequations}
This approximation is not only more accurate than approximating the whole MEOW with the late-time asymptote, but also leads to an integrable shear rate expression, which will be helpful in the next section.

Forward UCM check verifies that each of these shear rate expressions is valid for a range of $\mathrm{Wi}$, respectively. Fig. \ref{Fig:S1}(b) shows the instantaneous percentage error for the approximate waveforms. The solid black contours mark 5\% error. No error is larger than 10\%.

\subsubsection{MEOWs to put in the rheometer}
In order to implement these modified waveforms on a rheometer, we use the ``Arbitrary Wave'' on an ARES-G2 strain-controlled rheometer, which requires a strain input rather than a strain-rate input. We then need to find the approximated shear strain expression that consists of only elementary functions.

For $\mathrm{Wi}\le0.15$, we can use
\begin{equation}
    \gamma(t)=\frac{2\alpha t}{\sqrt{1-4\mathrm{Wi}^2}}.
\end{equation}

For $2.6\le\mathrm{Wi}\le10$, we can use
\begin{widetext}
\begin{equation}
    \gamma(t) = \frac{4\mathrm{Wi}}{2\mathrm{Wi}-1}\left\{ \sinh\left[\frac12\ln\left(\frac{2\mathrm{Wi}+1}{2\mathrm{Wi}-1}\right) + \frac{2\mathrm{Wi}-1}{2\mathrm{Wi}}\alpha t\right] - \sinh\left[\frac12\ln\left(\frac{2\mathrm{Wi}+1}{2\mathrm{Wi}-1}\right)\right]\right\}.
\end{equation}
\end{widetext}

For $\mathrm{Wi}>10$, we can use
\begin{equation}
    \gamma(t)=2\sinh\left(\alpha t\right),
\end{equation}
which corresponds to the affine limit $\theta\approx\chi$, and exponential shear best mimics steady planar extension.

For $0.15<\mathrm{Wi}<0.45$ and $0.55<\mathrm{Wi}<2.6$, we need to integrate the gap function, which leads to
\begin{widetext}
\begin{subequations}
    \begin{gather}
        \gamma(t)=\frac{2\alpha t}{\sqrt{1-4\mathrm{Wi}^2}}+G(t),\\
        \gamma(t) = \frac{4\mathrm{Wi}}{2\mathrm{Wi}-1}\left\{ \sinh\left[\frac12\ln\left(\frac{2\mathrm{Wi}+1}{2\mathrm{Wi}-1}\right) + \frac{2\mathrm{Wi}-1}{2\mathrm{Wi}}\alpha t\right] - \sinh\left[\frac12\ln\left(\frac{2\mathrm{Wi}+1}{2\mathrm{Wi}-1}\right)\right]\right\}+G(t),
    \end{gather}
\end{subequations}
\end{widetext}
respectively. Here,
\begin{equation}
    G(t)=\frac{2}{p^2}\left[(Ap+B+Bp\alpha t)e^{-p\alpha t}-(Ap+B)\right].
\end{equation}

For $\mathrm{Wi}=\frac12$, we have an exact expression for the shear rate, but direct integration does not yield an expression in elementary functions alone. We tackle this by approximating the integration. Direct integration of the shear rate for $\mathrm{Wi}=\frac12$ leads to
\begin{equation}
    \gamma=\sqrt{\alpha t\,(1-e^{-4\alpha t})}+\frac14\int_0^{4\varepsilon}\sqrt{x(1-e^{-x})}\,\mathrm{d}x.
\end{equation}
Define $I(\varepsilon)=\frac14\int_0^{4\varepsilon}\sqrt{x(1-e^{-x})}\,\mathrm{d}x$. At sufficiently large $\varepsilon$, there will be an asymptote for $I(\varepsilon)$, which is $I(\varepsilon)\simeq\frac43\varepsilon^{3/2}$. At sufficiently small $\varepsilon$, by doing Taylor expansion of the integrand, we can obtain another asymptote, which is $I(\varepsilon)\simeq2\varepsilon^2-\frac{4}{3}\varepsilon^3$. Similar to previously discussed differences between late-time and early-time behaviors of $\dot\gamma$, the large-$\varepsilon$ asymptote results in an overshoot at small $\varepsilon$. However, different from the previous case, these two asymptotes have the same value at $\varepsilon=0$. Instead of subtracting the gap, we do the correction on the large-$\varepsilon$ asymptote by multiplying a coefficient $D(\varepsilon)$, such that $\frac43\varepsilon^{3/2}D(\varepsilon)\simeq I(\varepsilon)$ at small $\varepsilon$, and $D(\varepsilon)\rightarrow1$ as $\varepsilon\rightarrow\infty$. By comparing the two asymptotes, we can obtain $D^2(\varepsilon)=\frac94\varepsilon-3\varepsilon^2+\mathcal{O}(\varepsilon^3)$. For the simplicity of the final expression, we then choose
\begin{equation}
    D^2(\varepsilon)=\left(1-e^{-4\varepsilon}\right)\left(1-Ee^{-q\varepsilon}\right)^2.
    \label{GapDesign:2}
\end{equation}
An leading-order expansion yields $D^2(\varepsilon)=4(1-E)^2\varepsilon+8(1-E)\left[Eq-(1-E)\right]\varepsilon^2+\mathcal{O}(\varepsilon^3)$. Matching the corresponding coefficient, we obtain $E=\frac14$ and $q=1$. Consequently, the correction coefficient can be obtained as $D(\varepsilon)=\sqrt{1-e^{-4\varepsilon}}\left(1-\frac14e^{-\varepsilon}\right)$, and $I(\varepsilon)=\frac13\varepsilon^{3/2}\sqrt{1-e^{-4\varepsilon}}\left(4-e^{-\varepsilon}\right)$. Therefore, we obtain the approximated MEOW for $\mathrm{Wi}=\frac12$ as
\begin{equation}
    \gamma(t)=\sqrt{\alpha t\,(1-e^{-4\alpha t})}\left[1+\frac{\alpha t}{3}(4-e^{-\alpha t})\right].
\end{equation}
This waveform is valid for $0.45\le\mathrm{Wi}\le0.55$.

We now summarize the $\mathrm{Wi}$-dependent MEOWs to use on the rheometer. For a viscoelastic sample with a relaxation time $\tau$ (we use viscosity-weighted relaxation time obtained from SAOS in our experiments), and a target Weissenberg number $\mathrm{Wi}$, this leads to a prescribed stretching rate $\alpha=\mathrm{Wi}/\tau$. The effective Hencky strain is then $\varepsilon=\alpha t$. The waveforms are
\begin{widetext}
\begin{equation}
    \gamma(t)=
    \begin{cases}
        \frac{2\varepsilon}{\sqrt{1-4\mathrm{Wi}^2}},
        & 0<\mathrm{Wi}\le0.15,\\
        \frac{2\varepsilon}{\sqrt{1-4\mathrm{Wi}^2}}+G(\varepsilon),
        & 0.15<\mathrm{Wi}<0.45,\\
        \sqrt{\varepsilon(1-e^{-4\varepsilon})}
        \left[1+\frac{\varepsilon}{3}(4-e^{-\varepsilon})\right],
        & 0.45\le\mathrm{Wi}\le0.55,\\
        \frac{2}{k}\left[\sinh(c+k\varepsilon)-\sinh c\right]+G(\varepsilon),
        & 0.55<\mathrm{Wi}<2.6,\\
        \frac{2}{k}\left[\sinh(c+k\varepsilon)-\sinh c\right],
        & 2.6\le\mathrm{Wi}\le10,\\
        2\sinh\varepsilon,
        & 10<\mathrm{Wi}.
    \end{cases}
\end{equation}
\end{widetext}
where $c=\frac12\ln\left|\frac{1+2\mathrm{Wi}}{1-2\mathrm{Wi}}\right|$, $k=\max\left(0,\,\frac{2\mathrm{Wi}-1}{2\mathrm{Wi}}\right)$, $A=\cosh c-1$, $p=\frac{\sqrt{A(1+k^2)}-k\sinh c}{A}$, $B=pA+k\sinh c$, and $G(\varepsilon)=\frac{2}{p^2}\left[(Ap+B+Bp\varepsilon)e^{-p\varepsilon}-(Ap+B)\right]$.

\subsection{SAOS and chirp characterization results}

\begin{figure}[ht!]
    \centering
    \includegraphics[width=3.37in]{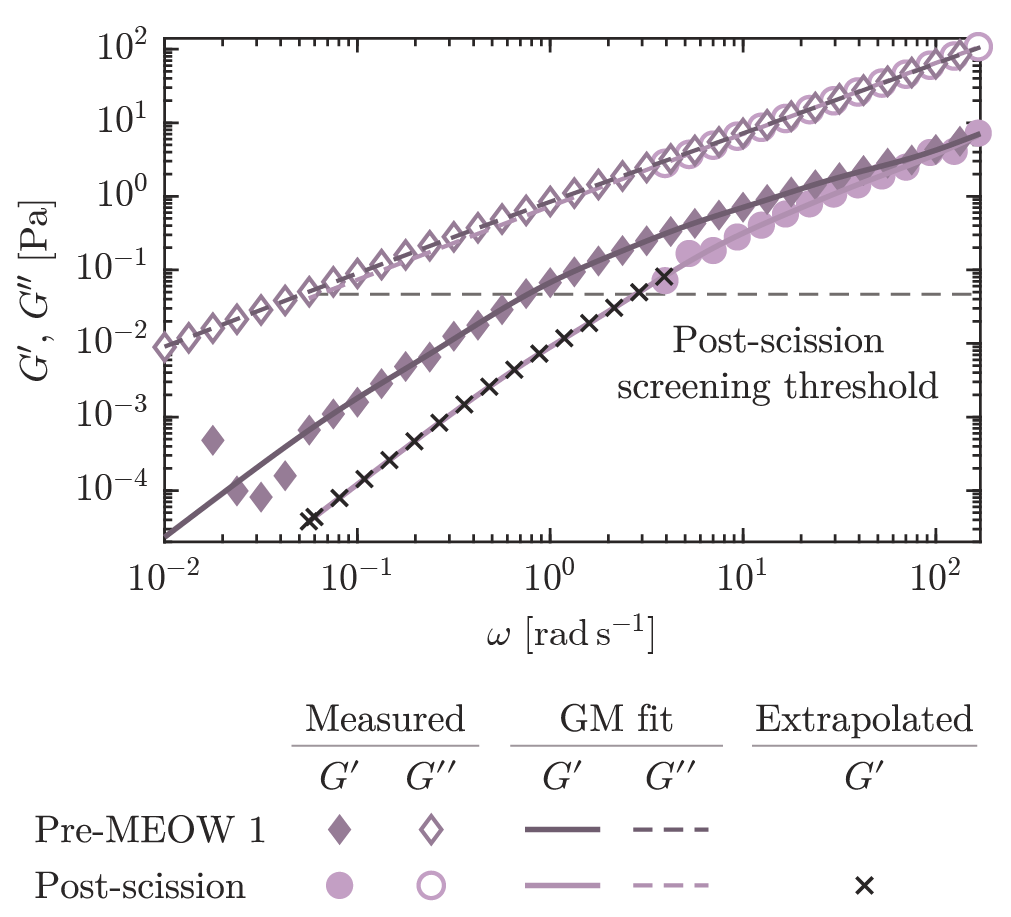}
    \caption{\textbf{Characterization of fluid pre-MEOW 1 and post-scission.} 
    Experimental data vs. model fits for a 5-mode generalized Maxwell model for the 0.3 wt\% PIB Boger Fluid pre-MEOW and post-scission in the CHIRP-MEOW cycle. Filled diamonds denote the full pre-MEOW 1 frequency sweep G' data. Filled circles denote the chirp post-MEOW 1. The dotted horizontal line depicts the low-torque limit post-scission for the chirp with a 25mm, 1-degree glass cone. 'x' symbols denotes necessary extrapolation of the $G'$ data, systematically matching the shape of the pre-scission data so as to improve the resolution of the General Maxwell model fit without removing the sample/ changing geometries.}
    \label{Fig:S2}
\end{figure}

Here we follow the same procedure as \citet{kroo2025unifying} to fit a 5-mode generalized Maxwell model to small-amplitude characterization data. See Table I and Fig. \ref{Fig:S2} for results. 

\begin{table*}[ht!]
\caption{Five-mode Generalized Maxwell fits before MEOW~1 and after scission. The solvent viscosity $\eta_s=0.5765~\mathrm{Pa\,s}$ was fitted before MEOW~1 and held fixed after scission. The modal viscosities are $\eta_{p,i}=G_i\tau_i$. The mean relaxation times are $\bar{\tau}_{\eta}=\sum_i\eta_{p,i}\tau_i/\sum_i\eta_{p,i}$ and $\bar{\tau}_G=\sum_iG_i\tau_i/\sum_iG_i$.}
\label{tab:meow-maxwell-fits}
\centering
\begingroup
\setlength{\tabcolsep}{3.6pt}
\renewcommand{\arraystretch}{1.14}
\begin{minipage}[t]{0.478\linewidth}
\begin{tabular*}{\linewidth}{@{\extracolsep{\fill}}crrr@{}}
\multicolumn{4}{c}{Pre-MEOW~1} \\[2pt]
\hline
Mode & $G_i$ (Pa) & $\tau_i$ (s) & $\eta_{p,i}$ (Pa$\cdot$s) \\
\hline
1 & 0.458 & 0.201 & 0.092 \\
2 & 18.1 & 0.00353 & 0.0638 \\
3 & 1.8 & 0.0374 & 0.0672 \\
4 & 0.0961 & 0.938 & 0.0901 \\
5 & 0.00187 & 8.27 & 0.0155 \\
\hline
\multicolumn{3}{@{}l}{Polymer viscosity $\eta_p$ (Pa$\cdot$s)} & 0.329 \\
\multicolumn{3}{@{}l}{Zero-shear viscosity $\eta_0$ (Pa$\cdot$s)} & 0.905 \\
\multicolumn{3}{@{}l}{Viscosity-weighted $\bar{\tau}_{\eta}$ (s)} & 0.712 \\
\multicolumn{3}{@{}l}{Modulus-weighted $\bar{\tau}_{G}$ (s)} & 0.0161 \\
\hline
\end{tabular*}
\end{minipage}\hfill%
\begin{minipage}[t]{0.478\linewidth}
\begin{tabular*}{\linewidth}{@{\extracolsep{\fill}}crrr@{}}
\multicolumn{4}{c}{Post-scission} \\[2pt]
\hline
Mode & $G_i$ (Pa) & $\tau_i$ (s) & $\eta_{p,i}$ (Pa$\cdot$s) \\
\hline
1 & 17.77 & 0.003055 & 0.05430 \\
2 & 6.559 & 0.003053 & 0.02002 \\
3 & 1.506 & 0.02597 & 0.03912 \\
4 & 0.3334 & 0.1156 & 0.03854 \\
5 & 0.006749 & 0.9838 & 0.006640 \\
\hline
\multicolumn{3}{@{}l}{Polymer viscosity $\eta_p$ (Pa$\cdot$s)} & 0.1586 \\
\multicolumn{3}{@{}l}{Zero-shear viscosity $\eta_0$ (Pa$\cdot$s)} & 0.7351 \\
\multicolumn{3}{@{}l}{Viscosity-weighted $\bar{\tau}_{\eta}$ (s)} & 0.07710 \\
\multicolumn{3}{@{}l}{Modulus-weighted $\bar{\tau}_{G}$ (s)} & 0.006059 \\
\hline
\end{tabular*}
\end{minipage}
\endgroup
\end{table*}

\subsection{Chirp processing details}

Here we follow the procedures of \citet{geri_time-resolved_2018} and \citet{das2026influence} to construct the complex viscosity from optimally windowed chirps with an optimized initial phase angle to construct: 
\begin{equation}
    G^*(\omega)=\frac{\hat{\sigma}_{xy}(\omega)}{\hat{\gamma}(\omega)},
    \qquad
    \left|\eta^*(\omega)\right|=\frac{\left|G^*(\omega)\right|}{\omega},
\end{equation}
where $\hat{\sigma}_{xy}(\omega)=\mathcal{F}\left\{\sigma_{xy}(t)\right\}$, $\hat{\gamma}(\omega)=\mathcal{F}\left\{\gamma(t)\right\}$, and $\mathcal{F}$ is the Fourier transform operator.

These measurements were used to construct the 5-mode generalized Maxwell fits needed to infer a viscosity-weighted average relaxation time. 

\subsection{Geometry Influence on Instrument Limits}
Per \citet{kroo2025unifying} recently (and originally from \citet{bird1977dynamics}), the motor speed limit $\Omega_{\text{max}}$ can be translated to a maximum shear rate on a cone-plate geometry by
\begin{equation}
    \dot\gamma_{\text{max}}=\frac{\Omega_{\text{max}}}{\beta},
\end{equation}
with $\beta$ the cone angle. For a parallel plate attachment, the same limit is given by
\begin{equation}
    \dot\gamma_{\text{max}}=\frac{\Omega_{\text{max}}R}{h},
\end{equation}
where $R$ is the plate radius and $h$ the gap height.

For the maximum limit of normal force transducer $F_{\text{max}}$ and torque transducer $T_{\text{max}}$, with a cone-plate attachment,
\begin{subequations}
    \begin{gather}
        N_{1,\,\text{max}}=\frac{2F_{\text{max}}}{\pi R^2},\\
        \sigma_{xy,\,\text{max}}=\frac{3T_{\text{max}}}{2\pi R^3};
    \end{gather}
\end{subequations}
with a parallel plate geometry,
\begin{subequations}
    \begin{gather}
        N_{1,\,\text{max}}=\frac{F_{\text{max}}}{\pi R^2},\\
        \sigma_{xy,\,\text{max}}=\frac{2T_{\text{max}}}{\pi R^3}.
    \end{gather}
\end{subequations}


\newpage
\bibliography{bibliography}

\end{document}